\pdfoutput=1
\documentclass{optica-article}
\journal{opticajournal}
\articletype{Research Article}
\usepackage{amsmath,bm}
\allowdisplaybreaks[1]
\usepackage{placeins}

\usepackage[export]{adjustbox}

\begin{document}

\title{Two Magnetically Driven Pathways to Zero-Charge Bound States in the Continuum and the Associated C-Point Chirality}

\author{Zhuofan~Yu\authormark{1}, Jiaju~Wu\authormark{2,7}, Haiyu~Meng\authormark{3}, Lingfeng~Wang\authormark{1}, Junqing~Li\authormark{1}, Tianbao~Yu\authormark{2}, Xingguang~Liu\authormark{1,4,*}, and~Yongkang~Dong\authormark{5,6}}

\address{\authormark{1}School of Physics, Harbin Institute of Technology, Harbin 150001, China\\
\authormark{2}School of Physics and Materials Science \& Jiangxi Provincial Key Laboratory of Photodetectors, Nanchang University, Nanchang 330031, China\\
\authormark{3}School of Physics and Optoelectronics, Xiangtan University, Xiangtan 411100, China\\
\authormark{4}Heilongjiang Provincial Key Laboratory of Advanced Quantum Functional Materials and Sensor Devices, Harbin 150001, China\\
\authormark{5}National Key Laboratory of Laser Spatial Information, Harbin Institute of Technology, Harbin 150001, China\\
\authormark{6}Zhengzhou Research Institute, Harbin Institute of Technology, Zhengzhou 450007, China}

\email{\authormark{7}e-mail: wujiaju@ncu.edu.cn\\
\authormark{*}Corresponding author: Liu\_xg@hit.edu.cn}

\begin{abstract*}
The recent observation of photonic bound states in the continuum (BICs) with zero topological charge has revealed that a radiation zero can persist without net polarization winding. This finding raises the question of what determines the pathway and threshold for a reversible, field-driven transition to zero topological charge. Using theory and full-wave simulations, we demonstrate two magnetically driven pathways to a symmetry-protected zero-charge BIC at $\Gamma$, each realized in a distinct fixed geometry of a magneto-optic photonic-crystal slab. In the merged-BIC configuration, an arbitrarily weak magneto-optic perturbation drives two circular polarization singularities (C points) away from $\Gamma$, reducing the central charge from $+1$ to $0$. In the separated-BIC configuration, each accidental BIC splits into two C points, but a finite perturbation is required for the inner pair to merge at $\Gamma$, raising the central charge from $-1$ to $0$. Our unified model shows that in both pathways, magnetic bias reverses the phase winding of one circularly polarized radiation component around $\Gamma$, leaving both components with the same winding number. Along the merging direction near $\Gamma$, the magnetically induced linear term dominates the cubic zero-field term in the merged-BIC configuration but must cancel the linear zero-field term in the separated-BIC configuration. The C points emerging from and approaching $\Gamma$ have opposite chirality under the same magnetic bias because different circular components vanish at these points. Reversing the magnetic field switches their handedness while preserving their positions and their common topological charge of $+1/2$. In the merged-BIC configuration, both reflection and transmission circular dichroism reverse sign at fixed frequency and incidence angle, with magnitudes exceeding 0.99. Our unified model explains how two distinct magnetically driven pathways lead to zero-charge BICs and further reveals the origin and magnetic tunability of the associated C-point chirality, paving the way for the design of magnetically switchable chiral photonic devices.
\end{abstract*}

\section{Introduction}
Bound states in the continuum (BICs) are localized eigenstates embedded in the radiation continuum yet decoupled from all open radiation channels, giving rise to an ideally infinite radiative quality factor $Q$~\cite{hsu2013observation,hsu2016bound,azzam2021photonic}. Optical BICs have been realized in photonic-crystal slabs, metasurfaces, and dielectric waveguides~\cite{hsu2013observation,koshelev2018asymmetric,bezus2018bound}. Common examples include symmetry-protected BICs and accidental BICs arising from radiation cancellation~\cite{lee2012observation,gao2016formation,ovcharenko2020bound}. A weak perturbation can open a radiation channel and transform a BIC into an optically accessible quasi-BIC with strong field confinement~\cite{koshelev2018asymmetric}. Such quasi-BICs enable high-$Q$ dielectric resonators, enhanced nonlinear optical responses, and low-threshold lasing~\cite{rybin2017high,koshelev2019nonlinear,koshelev2020subwavelength,wu2021bound,hwang2021ultralow,qin2025enhanced,qiu2025electro}.

In momentum space, a BIC corresponds to a zero of the far-field radiation amplitude, around which the polarization of neighboring resonances can form a vortex. The topological charge $q$ of a BIC is defined as the winding number of the far-field polarization azimuth along a counterclockwise loop enclosing the BIC and no other polarization singularities~\cite{zhen2014topological,doeleman2018experimental}. For a loop enclosing multiple polarization singularities, the winding number equals the sum of their topological charges. This total charge is conserved under continuous perturbations as long as the polarization azimuth remains well defined along the loop~\cite{zhen2014topological,yoda2020generation}. When several BICs merge, the resulting BIC therefore carries their combined topological charge~\cite{jin2019topologically,kang2022merging,lee2023merging,bai2025recovery}.

Symmetry breaking can also redistribute the topological charge of a single BIC among multiple polarization singularities~\cite{yoda2020generation,ye2020singular,zeng2021dynamics}. For example, breaking the twofold rotational symmetry $C_{2z}$ can split a unit-charge BIC into two circular-polarization singularities (C points)~\cite{liu2019circularly}. The radiation zero disappears, but the net polarization winding around the two C points is preserved because their half-integer charges sum to the original BIC charge~\cite{liu2019circularly,ye2020singular}. Conversely, a radiation zero can persist even when the net polarization winding around it vanishes, corresponding to a BIC with zero topological charge (zero-charge BIC)~\cite{li2026observation,gladyshev2022bound,ye2026highquality}. Ye theoretically predicted zero-charge accidental BICs in photonic-crystal slabs~\cite{ye2026highquality}. Li \textit{et al.} showed that structural shear can change the topological charge of an isolated BIC from $-1$ through $0$ to $+1$ while preserving the BIC itself~\cite{li2026observation}. Starting from a configuration in which accidental BICs merge with zero net charge, Hu \textit{et al.} used controlled symmetry breaking to concentrate C points of the same handedness near $\Gamma$, achieving robust chirality over a broad momentum range~\cite{hu2026robust}. These findings motivate us to investigate how nearby C points participate in the redistribution of topological charge around a symmetry-protected BIC.

Magneto-optic photonic crystals provide a platform for exploring such charge transfer without altering the structure's geometry. An out-of-plane magnetic bias breaks time-reversal symmetry $\mathcal{T}$ while preserving $C_{2z}$~\cite{tu2024magnetically}. In systems with initially degenerate modes, magneto-optic coupling has enabled spin--orbit-locked chiral BICs~\cite{zhao2024spin,mo2025brillouin}, self-biased chiral BICs~\cite{gong2026observation}, and robust intrinsic C points at $\Gamma$~\cite{lv2024robust}. Tu \textit{et al.} further showed that a magnetic field can shift C points generated by geometric breaking of $C_{2z}$ and, when $C_{2z}$ is preserved, tune the far-field polarization around a symmetry-protected BIC at $\Gamma$~\cite{tu2024magnetically}. When time-reversal symmetry is broken, $C_{2z}$ can still protect the radiation zero at $\Gamma$ without uniquely determining the winding of the surrounding polarization azimuth. The central question is then how a magnetic bias can reversibly drive the topological charge of a symmetry-protected BIC to zero and what sets the threshold for this transition.

Here, we demonstrate two magnetically driven pathways to a zero-charge BIC in a magneto-optic photonic-crystal slab, as illustrated in Figs.~\ref{fig:mechanism}(a) and \ref{fig:mechanism}(b). The two pathways originate from distinct zero-field BIC configurations controlled by the radius difference $\Delta r$ between the two cylinders in each supercell, whose radii are $r$ and $r-\Delta r$ [Figs.~\ref{fig:mechanism}(c) and \ref{fig:mechanism}(d)]. At $\Delta r=0.38r$, two accidental BICs are already merged with the symmetry-protected BIC at $\Gamma$, yielding $q_\Gamma=+1$. Upon application of a magnetic bias, two $q=+1/2$ C points of the same handedness emerge from $\Gamma$ and move in opposite directions, leaving behind a zero-charge BIC [Fig.~\ref{fig:mechanism}(a)]. At $\Delta r=0.075r$, two $q=+1$ accidental BICs initially flank the symmetry-protected BIC at $\Gamma$, which carries $q_\Gamma=-1$. Under magnetic bias, each accidental BIC splits into two $q=+1/2$ C points of opposite handedness. As the magnetic bias increases, the outer C points move apart, while the inner pair converges toward $\Gamma$ and merges with the central BIC to form a zero-charge BIC [Fig.~\ref{fig:mechanism}(b)].

To uncover the common physical origin of these two pathways to zero-charge BICs, we expand the two circularly polarized radiation amplitudes near $\Gamma$ under the symmetry constraints of the slab. The resulting unified model relates the evolution of $q_\Gamma$ to the interplay between the zero-field radiation amplitudes and magnetically induced terms linear in $k_x$, the momentum component along the BIC merging direction. A zero-charge BIC emerges when the two circular components acquire equal phase winding around $\Gamma$. In our two-dimensional model, this condition is met when the coefficients of the linear $k_x$ terms have opposite signs. At exact merging, the zero-field amplitudes scale as $k_x^3$ along the merging direction, so the oppositely signed linear terms dominate near $\Gamma$ even under an arbitrarily weak bias, giving a zero threshold. For initially separated BICs, a finite perturbation is needed to reverse the sign of one of the two initially nonzero, same-sign linear coefficients. The unified model further predicts opposite C-point chirality in the two pathways under the same magnetic bias. This contrast arises because one circular component vanishes at the C points emerging from $\Gamma$ and the other at those approaching it, yet all these C points carry the same topological charge of $+1/2$ [Figs.~\ref{fig:mechanism}(a) and \ref{fig:mechanism}(b)]. Full-wave simulations confirm that magnetic-field reversal switches the handedness of these C points while preserving their positions and topological charges. In the merged-BIC configuration, this reverses the chiral selectivity of both reflection and transmission at fixed frequency and incidence angle, with the magnitude of circular dichroism approaching unity in both channels. Taken together, these results establish how the momentum dependence of the zero-field radiation amplitudes near $\Gamma$ governs the pathways and thresholds for magnetically driven transitions to zero-charge BICs. The associated control of C-point chirality may guide the design of magnetically switchable chiral metasurfaces, nonreciprocal circular-polarization filters, and reconfigurable devices for polarization control in momentum space.

\FloatBarrier
\section{Structure and Magneto-Optic Model}\label{sec:structure}

\begin{figure}[htbp]
  \centering
  \includegraphics[max width=\linewidth,max height=0.7\textheight]{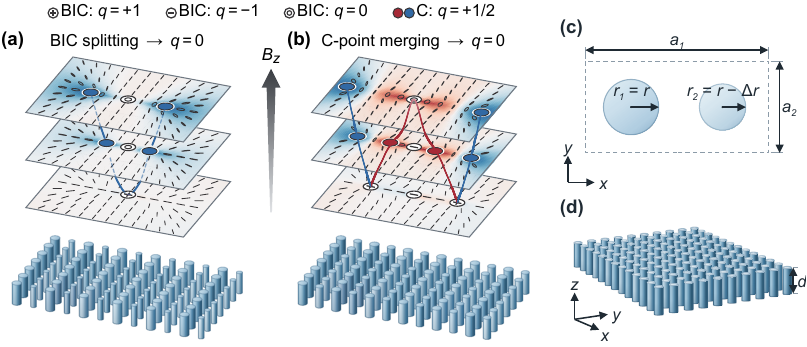}
  \caption{Two magnetically driven pathways to a zero-charge BIC.
  (a), (b) Far-field polarization in $k$ space as $B_z$ increases from zero (central arrow).
  (a) At $\Delta{}r=0.38r$, two C points emerge from the zero-field merged BIC at $\Gamma$, where the BIC persists with zero topological charge.
  (b) At $\Delta{}r=0.075r$, two initially separate accidental BICs split into C-point pairs, and the inner two C points merge with the symmetry-protected BIC at $\Gamma$ to form a zero-charge BIC.
  The color map represents $S_3$, and short lines and ellipses indicate the local polarization states.
  Red and blue dots mark C points of opposite handedness ($S_3=+1$ and $-1$, respectively), all with $q=+1/2$.
  Curves connecting the layers trace their trajectories.
  (c) Top view of the supercell. (d) Three-dimensional schematic of the slab.}
  \label{fig:mechanism}
\end{figure}

\begin{figure}[htbp]
  \centering
  \includegraphics[max width=\linewidth,max height=0.7\textheight]{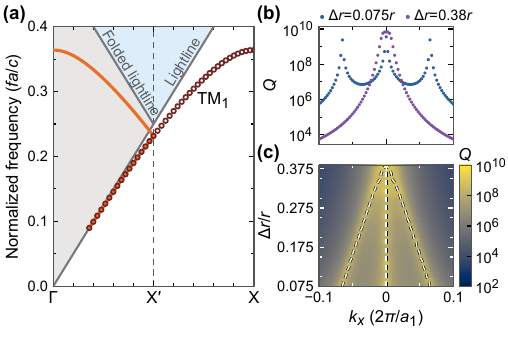}
  \caption{Brillouin-zone folding and $\Delta r$-driven BIC merging at zero magnetic bias.
  (a) Band structure along $\Gamma$--X. Red open circles and the orange line denote the original and folded TM$_1$ bands, respectively. Gray lines indicate the original and folded light lines, the vertical dashed line marks the folded zone boundary X$'$, and the shaded regions indicate the radiation continuum.
  (b) $Q$ versus $k_x$ along $k_y=0$ for $\Delta r=0.075r$ and $0.38r$.
  (c) $Q$ in the $k_x$--$\Delta r/r$ plane at $k_y=0$ (logarithmic color scale). White dashed lines trace the BIC positions, showing the two accidental BICs merging with the symmetry-protected BIC at $\Gamma$.}
  \label{fig:band}
\end{figure}

Figures~\ref{fig:mechanism}(c) and \ref{fig:mechanism}(d) show the photonic-crystal slab studied here, consisting of cylinders of height $d=1.4a$ arranged in a supercell with periods $a_1=2a$ and $a_2=1.2a$, where $a$ is the primitive lattice period along $x$ for cylinders of equal radii. Each supercell contains two cylinders along the $x$ axis with radii $r_1=r=0.2a$ and $r_2=r-\Delta r$. A nonzero $\Delta{}r$ breaks the symmetry under translation by $a$ along $x$, doubling the lattice period and folding the guided TM$_1$ band from the original X point into the light cone near $\Gamma$ [Fig.~\ref{fig:band}(a)]. The resulting perturbation enables radiative coupling of the folded modes to free space~\cite{wang2023brillouin,qin2025enhanced,qiu2025electro}. At zero magnetic bias, $\Delta{}r$ determines the initial BIC configuration by controlling the positions of the accidental BICs relative to the symmetry-protected BIC at $\Gamma$.

With the geometry fixed, we introduce a magneto-optic perturbation by applying a magnetic bias along the $z$ axis. The cylinders are modeled as a gyromagnetic medium with scalar relative permittivity $\varepsilon=9$ and relative permeability tensor~\cite{mo2025brillouin}
\begin{equation}
    \bar{\boldsymbol{\mu}} =
    \begin{pmatrix}
        1 & i\delta & 0\\
        -i\delta & 1 & 0\\
        0 & 0 & 1
    \end{pmatrix},
    \label{eq:mu}
\end{equation}
where $|\delta|$ measures the strength of gyrotropy, and $\delta>0$ ($\delta<0$) corresponds to a bias along $+z$ ($-z$). Material loss is neglected so that the quality factor $Q$ is determined solely by radiative decay. Eigenmodes are calculated using the finite-element method with Floquet periodic boundary conditions along the $x$ and $y$ axes and perfectly matched layers along the $z$ axis. For the $e^{i\omega t}$ convention, $Q=\mathrm{Re}(\omega)/[2\,\mathrm{Im}(\omega)]$, where $\omega$ is the complex eigenfrequency.

To characterize the far-field polarization of a mode at in-plane wave vector $\mathbf{k}=(k_x,k_y)$, we extract the zeroth-order Fourier component of the periodic part of the electric field in the upper half-space. Following Yoda and Notomi~\cite{yoda2020generation}, we map its $s$- and $p$-polarized components onto the $xy$ plane while preserving the shape of the polarization ellipse. The resulting two-dimensional far-field amplitude $\mathbf{c}(\mathbf{k})=(c_x,c_y)$ defines the unnormalized Stokes parameters
\begin{equation}
\begin{aligned}
    s_0&=|c_x|^2+|c_y|^2, & s_1&=|c_x|^2-|c_y|^2,\\
    s_2&=2\,\mathrm{Re}(c_x^*c_y), & s_3&=2\,\mathrm{Im}(c_x^*c_y),
\end{aligned}
\label{eq:stokes}
\end{equation}
and the normalized values $S_i=s_i/s_0$ ($i=1,2,3$), where $S_3=+1$ and $-1$ correspond to right- and left-handed circular polarization (RCP and LCP), respectively, when viewed facing the oncoming wave. The polarization topological charge is the winding number of the major-axis azimuth $\phi=\tfrac12\arg(S_1+iS_2)$ along a counterclockwise closed loop $L$~\cite{zhen2014topological,doeleman2018experimental},
\begin{equation}
    q=\frac{1}{2\pi}\oint_L \nabla_{\mathbf{k}}\phi\cdot d\mathbf{k},
    \label{eq:q}
\end{equation}
which takes integer values for BICs and half-integer values for C points~\cite{zhen2014topological,liu2019circularly}. In terms of the circular-polarization components
\begin{equation}
    D_\pm=\frac{c_x\mp ic_y}{\sqrt{2}},
    \label{eq:circ}
\end{equation}
a BIC satisfies $D_+=D_-=0$, whereas a C point ($|S_3|=1$) satisfies $D_+=0$ for LCP or $D_-=0$ for RCP. Provided the polarization trajectory along $L$ avoids the poles of the Poincar\'e sphere, it winds $2q$ times around the $S_3$ axis.

\FloatBarrier
\section{Geometry-Driven BIC Merging at Zero Magnetic Bias}

To identify the two initial BIC configurations, we scan $\Delta r$ at $\delta=0$. Along $k_y=0$, the $Q$ map in the $k_x$--$\Delta r/r$ plane [Fig.~\ref{fig:band}(c)] reveals three high-$Q$ branches. The central branch stays pinned at $k_x=0$ and corresponds to a symmetry-protected BIC at $\Gamma$, since the mode is even under $C_{2z}$ while the transverse field of a normally emitted plane wave is odd~\cite{gao2016formation,koshelev2018asymmetric}. The two side branches correspond to accidental BICs away from $\Gamma$, where the radiation amplitudes vanish through destructive interference~\cite{hsu2013observation,zhen2014topological}. Increasing $\Delta r$ draws these accidental BICs toward $\Gamma$ until all three coalesce at $\Delta r\approx0.38r$ [Fig.~\ref{fig:band}(c)]. This merging transforms the three separate peaks in $Q(k_x)$ at $\Delta r=0.075r$ into a single peak and enhances $Q$ near $\Gamma$ by more than an order of magnitude [Fig.~\ref{fig:band}(b)].

\begin{figure}[htbp]
  \centering
  \includegraphics[max width=\linewidth,max height=0.7\textheight]{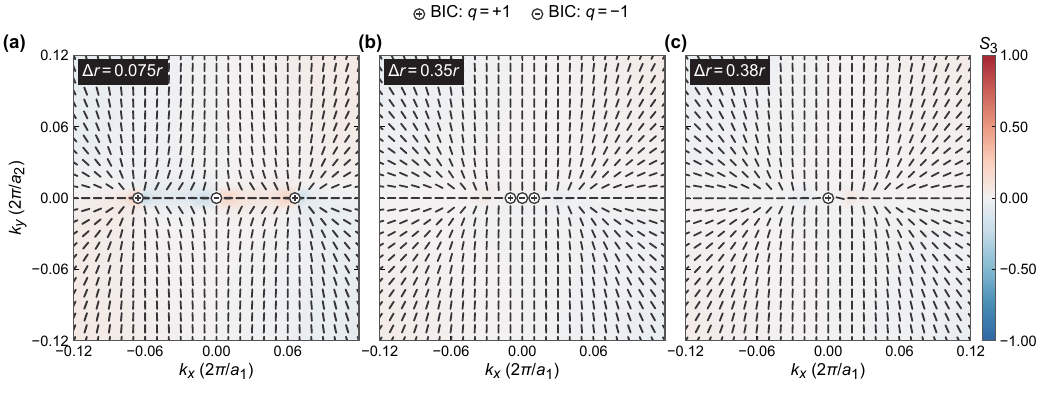}
  \caption{Far-field polarization during BIC merging at $\delta=0$ for (a) $\Delta r=0.075r$, (b) $0.35r$, and (c) $0.38r$. Short lines indicate the polarization ellipse azimuth, and color represents $S_3$. $\oplus$ and $\ominus$ mark BICs with $q=+1$ and $q=-1$, respectively.}
  \label{fig:dr}
\end{figure}

The far-field polarization maps in Fig.~\ref{fig:dr} reveal the topological charges of the BICs before and after merging. At $\Delta r=0.075r$, a $q=-1$ symmetry-protected BIC sits at $\Gamma$ with two $q=+1$ accidental BICs on either side [Fig.~\ref{fig:dr}(a)]. As $\Delta r$ reaches $0.35r$, the side vortices move close to $\Gamma$ [Fig.~\ref{fig:dr}(b)], and at $\Delta r=0.38r$ the three merge into a single BIC with $q_\Gamma=(-1)+(+1)+(+1)=+1$ [Fig.~\ref{fig:dr}(c)], consistent with topological charge conservation.
Notably, the merging eliminates the linear term in the radiation amplitude along $k_y=0$, leaving a leading cubic dependence on $k_x$ and hence $Q\propto|k_x|^{-6}$ near $\Gamma$~\cite{jin2019topologically,kang2022merging} (see Appendix~\ref{app:expansion} for the derivation).
In contrast, the radiation amplitude remains linear to leading order in $k_x$ when the BICs are separated. We next examine how this difference in scaling affects the evolution of $q_\Gamma$ under magnetic bias [Figs.~\ref{fig:mechanism}(a) and \ref{fig:mechanism}(b)].

\section{Magnetically Driven Pathways to Zero-Charge BICs}

\subsection{BIC Splitting in the Merged-BIC Configuration}
\begin{figure}[htbp]
  \centering
  \includegraphics[max width=\linewidth,max height=0.7\textheight]{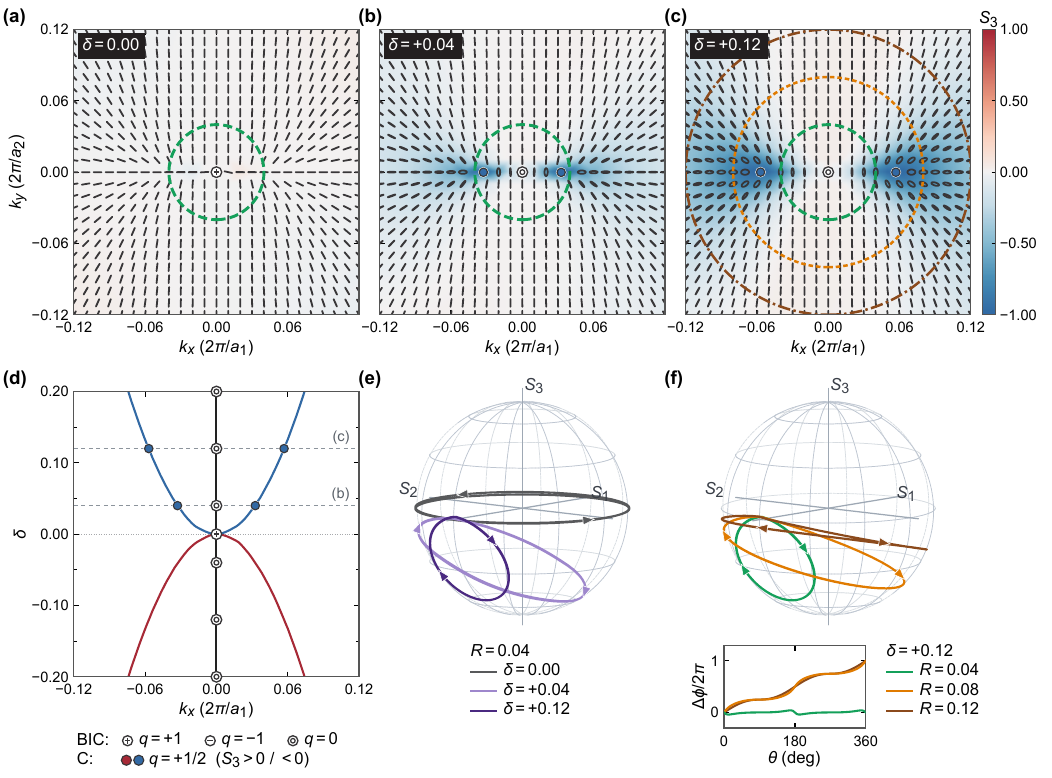}
  \caption{Formation of a zero-charge BIC via magnetically driven BIC splitting ($\Delta r=0.38r$).
  (a)--(c) Far-field polarization for $\delta=0$, $+0.04$, and $+0.12$, with the color map showing $S_3$ and the short black lines and ellipses indicating the local polarization states. Filled circles denote C points, and the symbols for BICs of different topological charges are defined below (d). Dashed circles indicate the integration loops centered at $\Gamma$ used in (e) and (f), with $R=0.04$ (green), $0.08$ (orange), and $0.12$ (brown).
  (d) BIC and C-point trajectories in the $k_x$--$\delta$ plane at $k_y=0$. Red and blue curves trace $q=+1/2$ C points of opposite handedness ($S_3=+1$ and $-1$, respectively). Horizontal dashed lines mark the values of $\delta$ used in (b) and (c).
  (e) Poincar\'e-sphere trajectories along the $R=0.04$ loop for $\delta=0$, $+0.04$, and $+0.12$.
  (f) Trajectories at fixed $\delta=+0.12$ for $R=0.04$, $0.08$, and $0.12$. In (e) and (f), arrows show the direction of traversal as the loop angle $\theta$ increases counterclockwise from $+k_x$. The inset in (f) shows the normalized accumulated azimuth change $\Delta\phi/2\pi$ versus $\theta$, with $\Delta\phi/2\pi=q$ at $\theta=360^\circ$.}
  \label{fig:merged}
\end{figure}

In the merged-BIC configuration ($\Delta r=0.38r$), a magnetic bias drives two C points away from $\Gamma$, leaving a zero-charge BIC at the center [Figs.~\ref{fig:merged}(a)--(c)]. At $\delta=0$, the far field is nearly linearly polarized ($S_3\approx0$) around the $q=+1$ merged BIC. The preserved $C_{2z}$ symmetry protects the radiation zero at $\Gamma$, yet an arbitrarily weak magneto-optic perturbation ($\delta\neq0$) changes $q_\Gamma$ from $+1$ to $0$. The original charge is then carried by two $q=+1/2$ C points on opposite sides of $\Gamma$, both with the same handedness ($S_3=-1$ for $\delta>0$) [blue dots in Figs.~\ref{fig:merged}(b) and \ref{fig:merged}(c)]. With increasing $\delta$, the two C points move outward along $k_x$, reaching $k_x\approx\pm0.033$ at $\delta=0.04$ and $\pm0.057$ at $\delta=0.12$ (in units of $2\pi/a_1$ throughout). Their distance from $\Gamma$ closely follows the square-root scaling $k_\mathrm{C}\propto|\delta|^{1/2}$ [Fig.~\ref{fig:merged}(d)].

To understand this splitting, we first examine the symmetry constraints on the far-field polarization. At $\delta=0$, the phase constraint imposed by $\mathcal{T}$, $C_{2z}$, and $\sigma_z$ symmetries keeps the far field nearly linearly polarized across the momentum range studied here (Appendix~\ref{app:symmetry}), so the two circular polarization components $D_+$ and $D_-$ can only vanish together at BICs. Applying the magnetic bias breaks $\mathcal{T}$ and lifts this phase constraint, allowing one of the two circular polarization components to develop two additional zeros away from $\Gamma$, while the preserved $C_{2z}$ symmetry still enforces $D_\pm(\Gamma)=0$. Meanwhile, the combined mirror-time-reversal symmetry $M_x\mathcal{T}$ holds for all $\delta$ and permits these C points to evolve along $k_y=0$ (Appendix~\ref{app:expansion}). Physically, the magnetic bias induces an orthogonal radiation component proportional to $\delta k_x$, which competes with the cubic zero-field component along $k_y=0$. For any nonzero $\delta$, the induced component dominates sufficiently close to $\Gamma$, explaining the zero threshold, while the balance between the two components gives $k_\mathrm{C}\propto|\delta|^{1/2}$, as described by the unified model in Section~\ref{sec:unified-model}.

Consistent with this scaling, the C-point trajectories in the $k_x$--$\delta$ plane [Fig.~\ref{fig:merged}(d)] are mirror symmetric about $\delta=0$. This symmetry arises from the combined action of time reversal $\mathcal{T}$ and $C_{2z}$, whereby $\mathcal{T}$ maps the system at $\delta$ to that at $-\delta$ and $C_{2z}$ restores the wave vector $\mathbf{k}$. Near normal incidence, neglecting the polarization dependence of direct scattering yields (Appendix~\ref{app:symmetry})
\begin{equation}
    \mathbf{c}_{-\delta}(\mathbf{k})\propto\mathbf{c}_{\delta}^{*}(\mathbf{k}).
    \label{eq:TC2}
\end{equation}
The C points therefore occur at the same wave vectors for opposite magnetic biases.

To verify the redistribution of topological charge during BIC splitting, we examine the $2q$ winding of the Poincar\'e-sphere trajectories around the $S_3$ axis, where $q$ is the total charge enclosed by the integration loop. Along a circular loop of radius $R=0.04$ centered at $\Gamma$ in normalized coordinates $(k_xa_1/2\pi,\,k_ya_2/2\pi)$ [green dashed circles in Figs.~\ref{fig:merged}(a)--(c)], the trajectory at $\delta=0$ lies near the equator ($S_3\approx0$) and winds twice around the $S_3$ axis ($2q=2$) [Fig.~\ref{fig:merged}(e)]. At $\delta=+0.04$, the trajectory shifts predominantly into the southern hemisphere ($S_3<0$) without changing its winding. Although $q_\Gamma=0$, the two $q=+1/2$ C points ($k_x\approx\pm0.033$) remain inside the loop, so the enclosed charge remains $q=+1$. By $\delta=+0.12$, the C points ($k_x\approx\pm0.057$) have moved outside the loop, leaving only the $q=0$ BIC at $\Gamma$, and the trajectory in the southern hemisphere no longer winds around the $S_3$ axis (see Appendix~\ref{app:negative} for negative magnetic bias).

We now fix $\delta=+0.12$ and vary the loop radius to distinguish the charge at $\Gamma$ from the total charge of the split singularities [Figs.~\ref{fig:merged}(c) and \ref{fig:merged}(f)]. Unlike the $R=0.04$ loop, the larger $R=0.08$ and $0.12$ loops enclose both C points, and the corresponding Poincar\'e-sphere trajectories wind twice around the $S_3$ axis. The final values of the normalized accumulated azimuth change $\Delta\phi/2\pi$ [inset of Fig.~\ref{fig:merged}(f)] give the enclosed charges of $0$, $+1$, and $+1$ for the three loops, respectively. These results confirm that the zero-charge BIC at $\Gamma$ emerges through a redistribution of topological charge that conserves the total charge of $+1$.

We next examine in Section~\ref{sec:cpoint-merging} how the same magneto-optic perturbation leads to a zero-charge BIC when the BICs are initially separated. In Section~\ref{sec:unified-model}, we further reveal the common physical origin of both pathways and their distinct thresholds through a unified theoretical model.

\subsection{C-Point Merging in the Separated-BIC Configuration}\label{sec:cpoint-merging}
\begin{figure}[!t]
  \centering
  \includegraphics[max width=\linewidth,max height=0.7\textheight]{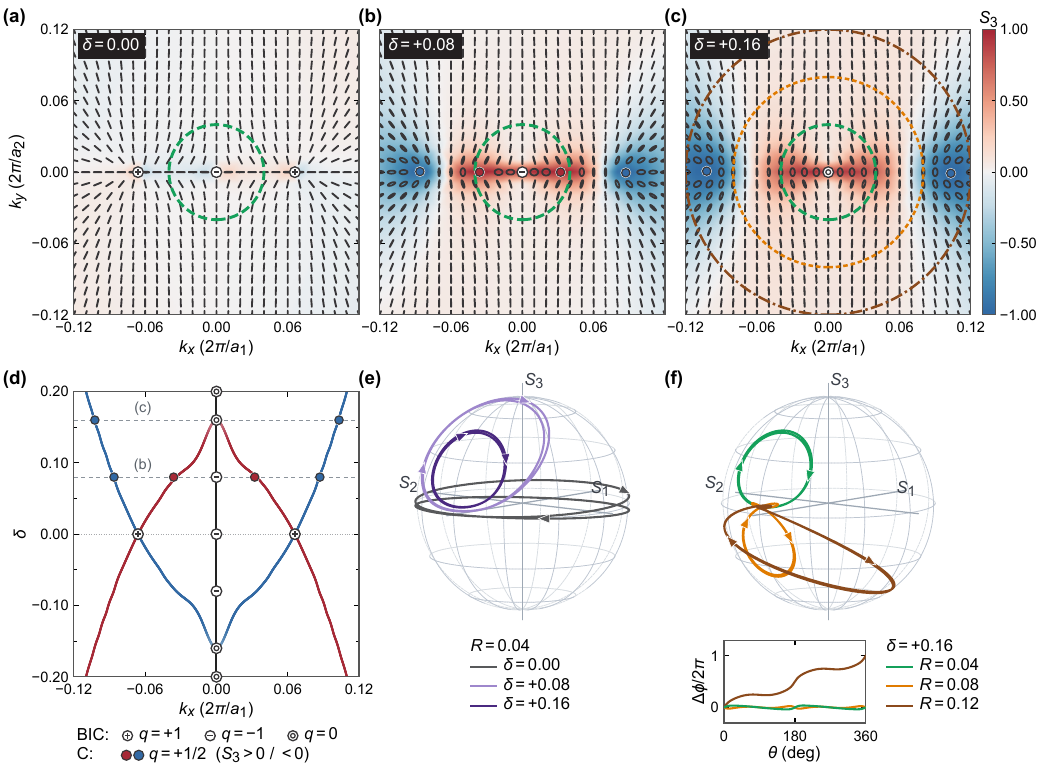}
  \caption{Formation of a zero-charge BIC via magnetically driven C-point merging ($\Delta{}r=0.075r$).
  (a)--(c) Far-field polarization for $\delta=0$, $+0.08$, and $+0.16$. Symbols, color coding, and integration loops are the same as in Fig.~\ref{fig:merged}.
  (d) BIC and C-point trajectories in the $k_x$--$\delta$ plane at $k_y=0$. Horizontal dashed lines mark the values of $\delta$ used in (b) and (c).
  (e) Poincar\'e-sphere trajectories along the $R=0.04$ loop for $\delta=0$, $+0.08$, and $+0.16$.
  (f) Trajectories at fixed $\delta=+0.16$ for the three loops. The arrows in (e) and (f) and the inset in (f) follow the same conventions as in Fig.~\ref{fig:merged}, with $\Delta\phi/2\pi=q$ at $\theta=360^\circ$.}
  \label{fig:unmerged}
\end{figure}

For $\Delta{}r=0.075r$, the $q=-1$ symmetry-protected BIC at $\Gamma$ is flanked by two $q=+1$ accidental BICs at $k_x\approx\pm0.066$ in the absence of magnetic bias [Fig.~\ref{fig:unmerged}(a)]. Under a weak magneto-optic perturbation, $C_{2z}$ symmetry preserves the central BIC, whereas each accidental BIC splits into two $q=+1/2$ C points of opposite handedness. Physically, the zero-field radiation amplitude vanishes linearly at each accidental BIC along $k_y=0$, and the magnetically induced orthogonal component enters $D_+$ and $D_-$ with opposite signs, shifting their zeros in opposite directions and forming inner and outer pairs of C points. At $\delta=+0.08$, the inner pair ($k_x\approx\pm0.034$) has $S_3>0$ and the outer pair ($k_x\approx\pm0.087$) has $S_3<0$ [Fig.~\ref{fig:unmerged}(b)]. The central BIC, however, retains its zero-field charge of $q_\Gamma=-1$.

Further increasing $\delta$ drives the two inner C points toward $\Gamma$ until they coalesce with the central BIC [Figs.~\ref{fig:unmerged}(c) and \ref{fig:unmerged}(d)], changing its charge to $q_\Gamma=(-1)+\tfrac12+\tfrac12=0$. The total charge remains $+1$ throughout the evolution and is carried entirely by the two outer C points at $k_x\approx\pm0.103$ when $\delta=+0.16$. Unlike BIC splitting in the merged-BIC configuration, C-point merging occurs only when the magneto-optic perturbation reaches a finite critical strength ($|\delta_\mathrm{c}|\approx0.16$ in the simulations). At this threshold, the magnetically induced term cancels the zero-field linear term in one of the two circular radiation amplitudes near $\Gamma$.

The Poincar\'e-sphere trajectories along the $R=0.04$ loop [Fig.~\ref{fig:unmerged}(e)] reveal how the total enclosed charge evolves as the inner C points approach and merge with the central BIC. At $\delta=0$, the trajectory winds twice around the $S_3$ axis near the equator ($q=-1$), in the opposite direction to the zero-field trajectory in Fig.~\ref{fig:merged}(e). At $\delta=+0.08$, the two inner C points have entered the loop, bringing the enclosed charge to $q=(-1)+\tfrac12+\tfrac12=0$ even though $q_\Gamma$ remains $-1$. The trajectory shifts into the northern hemisphere, passing near the north pole ($S_3\approx+1$) without winding around the $S_3$ axis. By $\delta=+0.16$, only the zero-charge BIC remains inside the loop ($q=q_\Gamma=0$), and the trajectory contracts to a smaller closed curve in the northern hemisphere (see Appendix~\ref{app:negative} for negative magnetic bias).

At fixed $\delta=+0.16$, the trajectories for $R=0.04$ and $0.08$ do not wind around the $S_3$ axis, whereas the trajectory for $R=0.12$ winds twice as the loop also encloses the two outer C points ($k_x\approx\pm0.103$) [Figs.~\ref{fig:unmerged}(c) and \ref{fig:unmerged}(f)]. The final values of $\Delta\phi/2\pi$ in the inset of Fig.~\ref{fig:unmerged}(f) give the corresponding enclosed charges of $0$, $0$, and $+1$, respectively. Although the $R=0.04$ and $0.08$ loops both enclose zero net charge, their polarization trajectories lie predominantly in opposite hemispheres [Figs.~\ref{fig:unmerged}(c) and \ref{fig:unmerged}(f)], with the $R=0.08$ trajectory extending slightly across the equator into the northern hemisphere near the $k_y$ axis.

BIC splitting and C-point merging thus provide two pathways to a zero-charge BIC, with topological charge redistributed away from $\Gamma$ in the former and toward $\Gamma$ in the latter.

\subsection{A Unified Model for the Formation of Zero-Charge BICs}\label{sec:unified-model}

The origin of these opposite charge redistributions can be understood from the phase winding of the two circularly polarized radiation amplitudes $D_\pm$ around $\Gamma$. Since $s_1+is_2=2D_+^*D_-$, the charge at $\Gamma$ is $q_\Gamma=(w_--w_+)/2$, where $w_\pm$ are the phase winding numbers of $D_\pm$ along a counterclockwise loop enclosing only the central BIC. The BIC at $\Gamma$ therefore has zero topological charge when $w_+=w_-$.

To determine when the phase windings are equal, we expand $D_\pm$ near $\Gamma$ using the $C_{2z}$ and $M_x\mathcal{T}$ symmetries and the bias-reversal relation in Eq.~(\ref{eq:TC2}). The resulting lowest-order two-dimensional model (Appendix~\ref{app:expansion}) is
\begin{equation}
    D_\pm\propto k_x\left(t+b\,k_x^2\mp\beta\delta\right)\mp i\,a_y\,k_y.
    \label{eq:model2D}
\end{equation}
Here $a_y$, $b$, and $\beta$ are real coefficients, with $\beta>0$ for both configurations under the conventions adopted in Section~\ref{sec:structure}. The zero-field coefficient $t$ of the linear $k_x$ term measures the geometric detuning from the BIC merging condition ($t=0$ for the merged-BIC configuration and $t<0$ for the separated-BIC configuration). The magneto-optic perturbation introduces opposite corrections to this coefficient in the two circular components, giving $t-\beta\delta$ for $D_+$ and $t+\beta\delta$ for $D_-$. For $a_y>0$, the signs of the two nonzero linear coefficients determine the phase winding numbers of $D_\pm$ around $\Gamma$, yielding
\begin{equation}
    q_\Gamma=\frac12\left[\mathrm{sgn}\left(t+\beta|\delta|\right)+\mathrm{sgn}\left(t-\beta|\delta|\right)\right].
    \label{eq:qGamma}
\end{equation}
Since the $ik_y$ terms in Eq.~(\ref{eq:model2D}) have opposite signs, $D_+$ and $D_-$ acquire the same phase winding when their linear $k_x$ coefficients are oppositely signed. Thus $q_\Gamma=0$ for $|\beta\delta|>|t|$. At the threshold $|\beta\delta_{\mathrm{c}}|=|t|$, one or both linear coefficients vanish (Appendix~\ref{app:expansion}). The same linear coefficients also govern the existence of off-$\Gamma$ zeros. For $b>0$, each circular component has a pair of such zeros along $k_y=0$ when its coefficient $t\mp\beta\delta$ is negative.

In the merged-BIC configuration ($t=0$), both linear $k_x$ coefficients vanish at zero field, leaving $D_\pm\propto{}bk_x^3\mp{}ia_yk_y$, which yields $w_\pm=\mp1$ and thus $q_\Gamma=+1$ for $a_y,b>0$. An arbitrarily weak magneto-optic perturbation then induces oppositely signed linear $k_x$ coefficients, reversing one of the two phase windings and thereby reducing $q_\Gamma$ to zero. Equation~(\ref{eq:model2D}) further shows that the circular component whose phase winding reverses acquires two additional zeros at $k_x=\pm{}k_{\mathrm{C}}$ along $k_y=0$, corresponding to two $q=+1/2$ C points with $k_{\mathrm{C}}=\sqrt{|\beta\delta|/b}$ [Fig.~\ref{fig:mechanism}(a)]. To leading order, $k_{\mathrm{C}}$ also sets the crossover scale between $Q\propto|k_x|^{-2}$ and $Q\propto|k_x|^{-6}$ along $k_y=0$ (Appendix~\ref{app:expansion}).

In the separated-BIC configuration ($t<0$), the zero-field amplitudes $D_\pm$ share two off-$\Gamma$ zeros at $(\pm{}k_0,0)$, with $k_0=\sqrt{-t/b}$, corresponding to the two accidental BICs. The nonzero linear term $tk_x$ gives $w_\pm=\pm1$ around $\Gamma$ and hence $q_\Gamma=-1$. Under magnetic bias, the zeros of $D_+$ and $D_-$ separate at each accidental BIC. Equation~(\ref{eq:model2D}) then gives $k_{\mathrm{in,out}}^2=k_0^2\mp|\beta\delta|/b$ for the inner and outer C-point pairs. Setting $k_{\mathrm{in}}=0$ gives the finite threshold $|\delta_{\mathrm{c}}|=bk_0^2/|\beta|=|t|/|\beta|$ for the inner pair to merge with the central BIC [Fig.~\ref{fig:mechanism}(b)]. At this threshold, one linear coefficient vanishes, leaving $bk_x^3$ as the leading term along $k_x$ in that circular component. Its phase winding reverses, giving $w_+=w_-$ and hence $q_\Gamma=0$. As $k_0\to0$, the threshold vanishes and the outer C points follow the same square-root scaling as in the merged-BIC configuration. Within this model, the zero-field linear radiation coefficient $t$ determines the pathway to a zero-charge BIC and, together with $\beta$, sets the critical perturbation strength.

Equation~(\ref{eq:model2D}) quantitatively reproduces the square-root scaling for BIC splitting. For C-point merging, the ratio $|\beta|/b\approx0.040$ extracted at $\delta=0.08$ yields $|\delta_{\mathrm{c}}|\approx0.11$, below the full-wave estimate of $0.16$. This discrepancy may arise from higher-order corrections in $\delta$, which become increasingly important as the two contributions to the linear radiation coefficient nearly cancel. The model captures the physical origin of the finite threshold and predicts its quadratic dependence on the zero-field BIC separation. A further test of the model follows from the sum rule $k_{\mathrm{in}}^2+k_{\mathrm{out}}^2=2k_0^2$, which is independent of $|\beta|/b$. The sum calculated from the simulated C-point positions agrees closely with $2k_0^2$ at $\delta=0.08$ and differs by approximately 5\% at $\delta=0.12$ (Appendix~\ref{app:expansion}).

The two pathways can also be understood geometrically in the three-dimensional $(k_x,\delta,\Delta{}r/r)$ parameter space shown in Appendix~\ref{app:3d}. In the $\delta=0$ plane, the two accidental-BIC branches meet the symmetry-protected BIC branch at $\Gamma$ as $\Delta{}r$ increases, whereas for $\delta\neq0$, C points of opposite handedness trace out distinct surfaces. The purple dashed line traces where these surfaces meet the $k_x=0$ plane, marking the boundary of the $q_\Gamma=0$ region. Zero-threshold BIC splitting and finite-threshold C-point merging thus correspond to two fixed-$\Delta{}r/r$ cross sections of the same C-point surfaces.

\FloatBarrier
\section{C-Point Chirality and Magnetically Switchable Circular Dichroism}\label{sec:chirality}

A close comparison of Figs.~\ref{fig:merged}(d) and \ref{fig:unmerged}(d) reveals that, for a given magnetic bias, the C points emerging from $\Gamma$ and those approaching it have opposite handedness. This difference can be traced to the sign of the third Stokes parameter $s_3$. As shown in Appendix~\ref{app:expansion}, the unified model in Eq.~(\ref{eq:model2D}) gives
\begin{equation}
    s_3=-2\beta\delta k_x^2(t+bk_x^2).
    \label{eq:s3main}
\end{equation}
The factor $t+bk_x^2$ takes the values $+|\beta\delta|$ and $-|\beta\delta|$ at the C points involved in BIC splitting and C-point merging, respectively.

The sign of this factor also determines on which side of the Poincar\'e-sphere equator a polarization state lies. For $t=0$, it remains positive away from the $k_y$ axis, confining all three trajectories to the same hemisphere [Fig.~\ref{fig:merged}(f)]. For $t<0$, it changes sign at $k_x=\pm k_0$, the zero-field positions of the accidental BICs. The $R=0.04$ loop lies entirely between these boundaries, whereas the $R=0.08$ loop crosses them, consistent with the predominantly opposite hemispherical distributions of their polarization trajectories [Fig.~\ref{fig:unmerged}(f)].

Although the C points involved in the two pathways map to opposite poles of the Poincar\'e sphere, they carry the same topological charge $q_{\mathrm C}=+1/2$. At a C point of handedness $h=S_3^{\mathrm C}=\pm1$, only $D_{-h}$ vanishes. Since the other circular component has zero phase winding around the C point, the winding-number relation in Section~\ref{sec:unified-model} reduces to
\begin{equation}
    q_{\mathrm C}=\frac{1}{2}h w_{\mathrm C},
    \label{eq:Ccharge}
\end{equation}
where $w_{\mathrm C}$ is the phase winding number of $D_{-h}$ along a small counterclockwise loop enclosing only that C point. To evaluate $w_{\mathrm C}$, we expand Eq.~(\ref{eq:model2D}) to first order about the C point at $(k_{\mathrm C},0)$, obtaining
\begin{equation}
    D_{-h}\propto 2bk_{\mathrm C}^{2}\Delta k_x+iha_y\Delta k_y,
    \label{eq:Clocal}
\end{equation}
where $\Delta k_x=k_x-k_{\mathrm C}$ and $\Delta k_y=k_y$. Since $a_y,b>0$, $D_{-h}$ winds once around the origin in the complex plane, counterclockwise for $h=+1$ and clockwise for $h=-1$, giving $w_{\mathrm C}=h$. Equation~(\ref{eq:Ccharge}) then yields $q_{\mathrm C}=h^2/2=+1/2$ for either handedness. The phase winding of $D_{-h}$ around $\Gamma$ reverses as the two C points transfer topological charge to or from the central BIC.

For a given magnetic bias, $D_{-h}$ corresponds to different circular components in the two pathways. Reversing the magnetic field interchanges the linear coefficients $t-\beta\delta$ and $t+\beta\delta$ of $D_+$ and $D_-$ in Eq.~(\ref{eq:model2D}). In both cases, the C points along $k_y=0$ retain their positions but reverse their handedness. Under the approximation in Eq.~(\ref{eq:TC2}), complex conjugation preserves $S_1$ and $S_2$ while reversing $S_3$, reflecting the polarization trajectories across the equator of the Poincar\'e sphere (Appendix~\ref{app:negative}). The polarization azimuth $\phi$ therefore remains unchanged along the integration loop, preserving the topological charge defined in Eq.~(\ref{eq:q}).

The invariance of the topological charge under magnetic-field reversal also follows directly from the mirror operation $M_y$, which maps the mode at $\delta$ to its counterpart at $-\delta$ (Appendix~\ref{app:symmetry}), yielding
\begin{equation}
    D_\pm(k_x,-k_y;-\delta)\propto D_\mp(k_x,k_y;\delta).
    \label{eq:MyCircular}
\end{equation}
The mirror operation reverses the orientation of an integration loop around any singularity on $k_y=0$. For the zero-charge BIC in either pathway, the two circular components thus retain equal phase winding numbers, $w_+=w_-=\mathrm{sgn}(\beta\delta)$ [Eq.~(\ref{eq:model2D})], although both change sign. At each C point, the phase winding number $w_{\mathrm C}$ of the vanishing circular component reverses sign together with the handedness $h$. Their product $hw_{\mathrm C}$ remains unchanged, allowing the C-point chirality to switch at a fixed topological charge of $+1/2$ [Eq.~(\ref{eq:Ccharge})].

\begin{figure}[htbp]
  \centering
  \includegraphics[max width=\linewidth,max height=0.7\textheight]{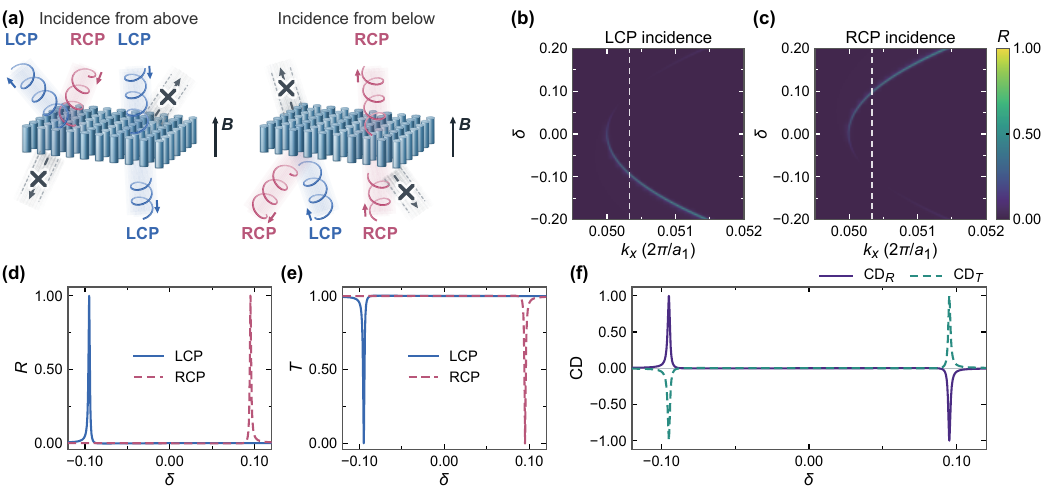}
  \caption{Circular-polarization-selective reflection and transmission in the merged-BIC configuration ($\Delta{}r=0.38r$).
  (a) Schematic of polarization-selective scattering with $\bm{B}$ along $+z$. For incidence from above, RCP light is preferentially reflected as LCP light, whereas LCP light is transmitted with its handedness preserved. The roles of LCP and RCP are interchanged for incidence from below. Gray beams with crosses denote suppressed channels.
  (b), (c) Simulated reflectance in the $k_x$--$\delta$ plane at $k_y=0$ and $fa/c=0.38089$ for (b) LCP and (c) RCP light incident from above. White dashed lines mark $k_xa_1/(2\pi)=0.05033$.
  (d) Reflectance, (e) transmittance, and (f) circular dichroism in reflection and transmission, $\mathrm{CD}_R$ and $\mathrm{CD}_T$ [Eq.~(\ref{eq:CD})], as functions of $\delta$ along the white dashed lines in (b) and (c).}
  \label{fig:spectrum}
\end{figure}

We next examine how this reversal of handedness in modal radiation affects the polarization selectivity of resonant excitation. Figure~\ref{fig:spectrum}(a) illustrates how the resonance in the merged-BIC configuration ($\Delta r=0.38r$) couples preferentially to RCP light incident from above and LCP light incident from below under a magnetic bias along $+z$. For incidence from above, the RCP field and the mode's upward LCP radiation at the C points share the same sense of electric-field rotation in the $xy$ plane. Against a nearly transparent background, the resonantly coupled polarization is preferentially reflected, while the orthogonal polarization is transmitted, as in chiral quasi-BIC metasurfaces~\cite{overvig2021chiral}.

Figures~\ref{fig:spectrum}(b) and \ref{fig:spectrum}(c) show the simulated reflectance $R$ in the $k_x$--$\delta$ plane for LCP and RCP light incident from above, respectively, at $k_y=0$ and a fixed frequency $fa/c=0.38089$. The dominant resonant branches for LCP ($\delta<0$) and RCP ($\delta>0$) incidence are mirror images about $\delta=0$, as required by the same mirror operation $M_y$ that governs the reversal of C-point chirality [Eq.~(\ref{eq:MyCircular})].

At a fixed incidence angle corresponding to $k_xa_1/(2\pi)=0.05033$, the white dashed lines in Figs.~\ref{fig:spectrum}(b) and \ref{fig:spectrum}(c) intersect the two dominant resonant branches at $\delta\approx-0.095$ and $\delta\approx+0.095$, respectively. These intersections lie close to the C-point trajectories in Fig.~\ref{fig:merged}(d), consistent with the square-root scaling derived in Section~\ref{sec:unified-model}, which predicts $k_\mathrm{C}\approx0.051$ at $|\delta|=0.095$. Figures~\ref{fig:spectrum}(d) and \ref{fig:spectrum}(e) show that at $\delta\approx-0.095$, $R_\mathrm{LCP}\approx1$ and $T_\mathrm{RCP}\approx1$. Reversing the magnetic bias interchanges the roles of LCP and RCP without changing the frequency or incidence angle.

\newpage
We quantify this polarization contrast through the circular dichroism in reflection and transmission [Fig.~\ref{fig:spectrum}(f)],
\begin{equation}
    \mathrm{CD}_R=R_\mathrm{LCP}-R_\mathrm{RCP},\qquad \mathrm{CD}_T=T_\mathrm{LCP}-T_\mathrm{RCP}.
    \label{eq:CD}
\end{equation}
Energy conservation ($R+T=1$ for each incident polarization) gives $\mathrm{CD}_T=-\mathrm{CD}_R$. The simulated values of $(\mathrm{CD}_R,\mathrm{CD}_T)$ are $(+0.998,-0.997)$ and $(-0.999,+0.998)$ at $\delta\approx-0.095$ and $+0.095$, respectively. The reversal of C-point chirality is thus accompanied by simultaneous sign changes in $\mathrm{CD}_R$ and $\mathrm{CD}_T$, while each C point retains its topological charge of $+1/2$.

\FloatBarrier

\section{Conclusion}
We have demonstrated two magnetically driven pathways to zero-charge BICs in photonic-crystal slabs of fixed geometry. BIC splitting reduces the topological charge of the symmetry-protected BIC at $\Gamma$ from $+1$ to $0$, whereas C-point merging raises it from $-1$ to $0$, with the radiation zero preserved in both cases. Our unified model traces the distinct thresholds of these pathways to the linear momentum dependence of the zero-field radiation amplitudes along the BIC merging direction. At exact BIC merging, the linear terms vanish, allowing an arbitrarily weak magneto-optic perturbation to reverse the phase winding of one circular component. For initially separated BICs, a finite perturbation is required to overcome the existing linear term. The lowest-order model predicts that this threshold scales quadratically with the zero-field distance of the accidental BICs from $\Gamma$ for a fixed ratio of the expansion coefficients.

For a given magnetic bias, the C points emerging from $\Gamma$ and those approaching it have opposite handedness yet carry the same topological charge of $+1/2$. Magnetic-field reversal switches the C-point chirality while preserving the topological charge through a simultaneous reversal of the phase winding of the vanishing circular component. In the merged-BIC configuration, this chirality switching reverses the signs of both reflection and transmission circular dichroism at fixed frequency and incidence angle, with both magnitudes exceeding 0.99. These findings may guide the design of photonic-crystal slabs with magnetically switchable chiral responses near zero-charge BICs.
\FloatBarrier
\appendix
\makeatletter
\renewcommand\@seccntformat[1]{\@nameuse{prefix@#1}\csname the#1\endcsname.\quad}
\def\prefix@section{Appendix~}
\makeatother
\renewcommand{\theequation}{\Alph{section}\arabic{equation}}
\counterwithin*{equation}{section}

\section{Symmetry Constraints on Far-Field Radiation}
\label{app:symmetry}

The freestanding slab possesses mirror symmetry $\sigma_z$, twofold rotational symmetry $C_{2z}$, and mirror planes $M_x$ and $M_y$ passing through the cylinder centers. A magnetic bias $B_z$ is invariant under $C_{2z}$ and $\sigma_z$ but odd under $M_x$ and $M_y$. Across the frequency and momentum range studied ($fa/c\approx0.38$, $|k_x|\le0.12\,(2\pi/a_1)$, $|k_y|\le0.12\,(2\pi/a_2)$), only the zeroth diffraction order is open (the first order along the $x$ axis opens above $fa/c\approx0.44$), leaving a single two-polarization radiation channel in each half-space, and the mode branch remains nondegenerate for $|\delta|\le0.20$.

\emph{Symmetry-protected BIC at $\Gamma$.} Because the eigenmode is even under $C_{2z}$ while the in-plane field of a normally emitted plane wave is odd, radiation at $\Gamma$ vanishes, $\mathbf{c}(\Gamma)=0$~\cite{gao2016formation,koshelev2018asymmetric}. Since the magnetic bias preserves $C_{2z}$ and the $C_{2z}$ eigenvalue of a nondegenerate branch cannot change continuously with $\delta$, $\Gamma$ remains a BIC for all $\delta$, with its numerical $Q$ reaching the precision limit ($\sim10^9$).

\emph{Far-field polarization at $\delta=0$.} In an open slab, $\mathcal{T}$ maps outgoing waves onto incoming ones and couples the eigenmode radiation to direct (nonresonant) scattering. When $C_{2z}$, $\mathcal{T}$, and $\sigma_z$ are all present, the phase difference between the two linear-polarization components of the far field is fixed (up to $\pi$) by the direct reflection and transmission coefficients of the background slab~\cite{hsu2017polarization}. Near normal incidence, these coefficients become polarization independent, driving the phase difference toward $0$ or $\pi$. At $\delta=0$, the far field is therefore nearly linear across our momentum window [$S_3\approx0$ in Fig.~\ref{fig:dr}], preventing $D_+$ or $D_-$ from vanishing individually and restricting all singularities to common zeros (BICs). At such small ellipticity, the charge defined after subtracting the direct-scattering phase~\cite{hsu2017polarization} coincides with the winding of the major axis~\cite{zhen2014topological}.

\emph{Role of the magnetic bias.} Breaking $\mathcal{T}$ lifts this phase locking, allowing the zeros of $D_+$ and $D_-$ to separate so that off-$\Gamma$ BICs split into C points~\cite{liu2019circularly,yin2020observation}.

\emph{Correspondence between $\pm\delta$.} Under $\mathcal{T}$, the system at $\delta$ maps onto that at $-\delta$. Lorentz reciprocity with $\bar{\boldsymbol{\mu}}(\delta)^{\mathrm{T}}=\bar{\boldsymbol{\mu}}(-\delta)$ equates the complex eigenfrequencies at $(\mathbf{k},\delta)$ and $(-\mathbf{k},-\delta)$, and $C_{2z}$ then yields $\omega(\mathbf{k},\delta)=\omega(\mathbf{k},-\delta)$, so $Q$ is strictly even in $\delta$. Under the same neglect of the polarization-dependent direct-scattering phase, $\mathcal{T}C_{2z}$ leads to Eq.~(\ref{eq:TC2}), whose complex conjugation flips only $S_3$ while preserving all singularity positions and topological charges.

\emph{$M_x\mathcal{T}$ symmetry.} Because $M_x$ reverses $B_z$ and $\mathcal{T}$ reverses it back, $M_x\mathcal{T}$ (and likewise $M_y\mathcal{T}$) remains a symmetry for arbitrary $\delta$. It maps $(k_x,k_y)$ to $(k_x,-k_y)$ and leaves every point on $k_y=0$ invariant, forcing $c_x$ and $c_y$ along this line to differ in phase by $\pm\pi/2$ (within the approximation above) so that the polarization ellipse axes align with the $x$ and $y$ axes. Since $M_x\mathcal{T}$ preserves handedness, C points must appear either on $k_y=0$ or in symmetric pairs at $(k_x,\pm k_y)$; all C points observed here lie on $k_y=0$.

\section{Derivation of the Unified Radiation Model}
\label{app:expansion}

Along $k_y=0$, the radiative decay rate scales as
\begin{equation}
    \gamma_\mathrm{rad}\propto|D_+|^2+|D_-|^2,\qquad Q\propto\gamma_\mathrm{rad}^{-1}.
    \label{eq:gamma}
\end{equation}
For a mode that is even under $C_{2z}$, $D_\pm(-k_x,\delta)=-D_\pm(k_x,\delta)$, so $D_\pm$ contains only odd powers of $k_x$, with the overall factor $k_x$ reflecting the symmetry-protected BIC at $\Gamma$. While $C_{2z}$ alone does not fix the phases of the expansion coefficients, the $M_x\mathcal{T}$ constraint discussed in Appendix~\ref{app:symmetry} implies $(c_x,c_y)\propto(-c_x^*,c_y^*)$ on $k_y=0$. Choosing a suitable global phase then gives
\begin{equation}
    c_x=iu(k_x,\delta),\qquad c_y=v(k_x,\delta),\qquad D_\pm=\frac{i\,(u\mp v)}{\sqrt2},
    \label{eq:uv}
\end{equation}
with real functions $u$ and $v$. The condition $D_\pm=0$ thus reduces to a single real equation $u\mp v=0$ that can be satisfied by tuning $k_x$ along $k_y=0$, allowing C points to lie stably on this line (Fig.~\ref{fig:merged} and Appendix~\ref{app:negative}).

At $\delta=0$, $M_y$ fixes the mode parity on $k_y=0$ so that the far field is purely $x$ polarized~\cite{hsu2017polarization} and $v(k_x,0)=0$. Equation~(\ref{eq:TC2}) further requires $u$ to be even and $v$ odd in $\delta$, while the merging condition eliminates the linear term of $u$ at $\delta=0$, leaving the lowest-order expansion
\begin{equation}
    \begin{aligned}
    &u=k_x\left(b\,k_x^2+b'\delta^2+\cdots\right),\qquad v=k_x\left(\beta\delta+\cdots\right),\\
    &D_\pm=\frac{i\,k_x}{\sqrt2}\left(b\,k_x^2\mp\beta\delta+b'\delta^2+\cdots\right),
    \end{aligned}
    \label{eq:Dexp}
\end{equation}
where $b$, $b'$, and $\beta$ are real, and terms of order $k_x^4$, $\delta k_x^2$, $\delta^3$, and higher are omitted.

At $\delta=0$, $D_\pm\propto k_x^3$ and hence $Q\propto|k_x|^{-6}$. For $\delta\neq0$, the bracket in Eq.~(\ref{eq:Dexp}) vanishes at
\begin{equation}
    k_{\mathrm{C}}^2\simeq\pm\frac{\beta\delta}{b}
    \label{eq:kC}
\end{equation}
for $D_+$ and $D_-$, respectively. Only one sign on the right-hand side is positive for a given $\delta$, so just one circular-polarization component acquires a real zero and the sign of $\delta$ selects the C-point handedness. The resulting scaling $k_\mathrm{C}=|\beta\delta/b|^{1/2}$ agrees closely with our numerical results, where the C points at $k_x\approx\pm0.033$, $\pm0.057$, $\pm0.066$, and $\pm0.074$ for $|\delta|=0.04$, $0.12$, $0.16$, and $0.20$ (Fig.~\ref{fig:merged} and Appendix~\ref{app:negative}) give $k_\mathrm{C}/|\delta|^{1/2}=0.165$, $0.165$, $0.165$, and $0.166$, and predict $k_\mathrm{C}\approx0.051$ at the Section~\ref{sec:chirality} operating bias $|\delta|=0.095$. Because this one-dimensional expansion determines only the C-point positions and $Q$ scaling, we turn to a two-dimensional model below to obtain the topological charges.
\begin{figure}[!htbp]
  \centering
  \includegraphics[max width=\linewidth,max height=0.7\textheight]{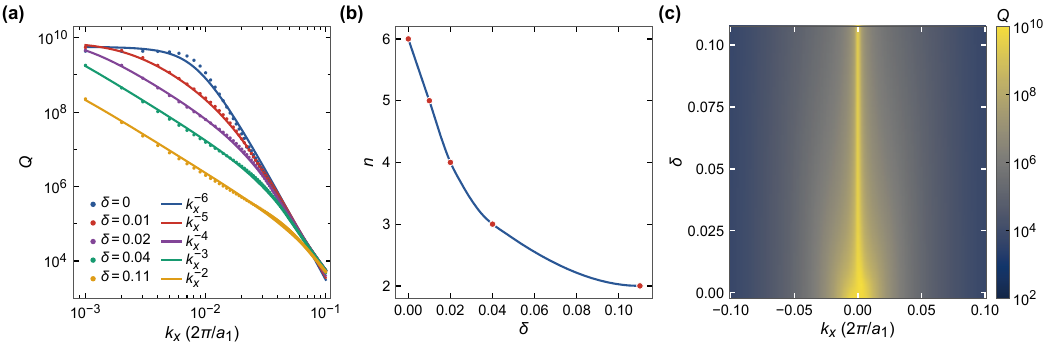}
  \caption{Magneto-optic tuning of the quasi-BIC $Q$ scaling in the merged-BIC configuration.
  (a) $Q(k_x)$ along $k_y=0$ for several $\delta$. Dots are numerical results, and solid lines are references $Q\propto k_x^{-n}$ with $n=6$, 5, 4, 3, and 2.
  (b) Effective exponent $n$ extracted from the log--log curves. (c) $Q$ in the $k_x$--$\delta$ plane (logarithmic color scale).}
  \label{fig:S_Qdecay}
\end{figure}

Substituting Eq.~(\ref{eq:Dexp}) into Eq.~(\ref{eq:gamma}) yields
\begin{equation}
    \gamma_\mathrm{rad}=B_2k_x^2+B_4k_x^4+B_6k_x^6+\cdots,
    \label{eq:gexp}
\end{equation}
with $B_2=\beta^2\delta^2$, $B_4=2bb'\delta^2+\cdots$, and $B_6=b^2$. The $\pm\delta k_x^4$ cross terms cancel between $D_+$ and $D_-$, keeping $\gamma_\mathrm{rad}$ even in $\delta$. The $k_x^2$ and $k_x^6$ terms balance at $k^*=(B_2/B_6)^{1/4}=k_\mathrm{C}$, where the $k_x^4$ term is higher order ($\delta^4$ versus $|\delta|^3$), so $Q$ crosses over from $|k_x|^{-2}$ for $|k_x|\ll k^*$ to $|k_x|^{-6}$ for $|k_x|\gg k^*$. At $\delta=0.04$, piecewise fits to Fig.~\ref{fig:S_Qdecay}(a) give local slopes of roughly $-2.1$, $-2.4$, and $-4.6$ over $0.003<k_x<0.01$, $0.01<k_x<0.03$, and $0.03<k_x<0.1$, consistent with a crossover near $k^*\approx0.033$. As $k^*$ increases with $\delta$, fitting over a fixed momentum window produces the effective exponents $n\approx5$, 4, 3, and 2 in Fig.~\ref{fig:S_Qdecay}(b), reflecting this crossover rather than new asymptotic scaling exponents; the saturation of $Q$ near $4\times10^9$ at $\delta=0$ and $k_x<0.005$ is due to numerical precision. The corresponding $Q$ distribution in the $k_x$--$\delta$ plane is shown in Fig.~\ref{fig:S_Qdecay}(c).

\emph{Two-dimensional lowest-order model.} Introducing a real geometric detuning $t$ ($t=0$ at the merging condition and $t<0$ for smaller $\Delta r$) and imposing $C_{2z}$ (which makes $\mathbf{c}$ odd in $\mathbf{k}$), the mirror symmetries $M_x$ and $M_y$ at $\delta=0$ (making $c_x$ odd in $k_x$ and even in $k_y$, and $c_y$ the opposite), $\mathcal{T}C_{2z}$, and $M_x\mathcal{T}$ leads to the lowest-order far field
\begin{equation}
    c_x=i\,k_x\left(t+b\,k_x^2\right),\qquad c_y=\beta\delta\,k_x+i\,a_y\,k_y,
    \label{eq:c2D}
\end{equation}
with real $a_y$, $b$, and $\beta$, recovering Eq.~(\ref{eq:model2D}). An additional $g\delta k_y$ term in $c_x$ is symmetry allowed, but for $|g\delta|<|a_y|$ it leaves the singularities intact.

All zeros of $D_\pm=\tfrac{i}{\sqrt2}\left[k_x\left(t+b\,k_x^2\mp\beta\delta\right)\mp i\,a_y\,k_y\right]$ lie on $k_y=0$, comprising the common zero at $\Gamma$ (the symmetry-protected BIC) and the single-component zeros at $k_x^2=(-t\pm\beta\delta)/b$ (C points, reducing to accidental BICs at $k_x^2=-t/b$ when $\delta=0$). Since $s_1+is_2=2D_+^*D_-$, the charge of a singularity is $q=(w_--w_+)/2$, where $w_\pm$ are the winding numbers of $D_\pm$. Expanding around $\Gamma$ gives $D_+\propto(t-\beta\delta)k_x-ia_yk_y$ and $D_-\propto(t+\beta\delta)k_x+ia_yk_y$, which for $a_y>0$ and nonzero linear $k_x$ coefficients yield $w_+=\mathrm{sgn}(\beta\delta-t)$ and $w_-=\mathrm{sgn}(t+\beta\delta)$, recovering Eq.~(\ref{eq:qGamma}). When a linear coefficient vanishes, the cubic term $bk_x^3$ determines the corresponding winding number ($w_\pm=\mp1$ for $b>0$). At $t=\delta=0$, the far field simplifies to $i\,(b\,k_x^3,\,a_y\,k_y)$ and gives $q_\Gamma=+1$ for $b>0$.
\begin{figure}[!htbp]
  \centering
  \includegraphics[max width=\linewidth,max height=0.7\textheight]{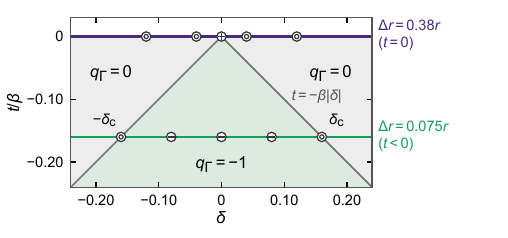}
  \caption{Schematic phase diagram of $q_\Gamma$ from Eq.~(\ref{eq:qGamma}), with $t$ in units of $\beta$. The green and gray regions have $q_\Gamma=-1$ and $q_\Gamma=0$. The purple ($t=0$) and green ($t<0$) lines represent the merged-BIC and separated-BIC configurations, respectively. The symbols indicate $q_\Gamma$ at selected values of $\delta$, following the conventions in Figs.~\ref{fig:merged}(d) and \ref{fig:unmerged}(d). The green line is positioned to match the numerical threshold $|\delta_\mathrm{c}|\approx0.16$. Only $t\le0$ is shown.}
  \label{fig:S_phase}
\end{figure}

When $t=0$, the single C-point pair at $k_\mathrm{C}^2=\beta|\delta|/b$ reproduces Eq.~(\ref{eq:kC}), with $k_\mathrm{C}\approx0.165|\delta|^{1/2}$ giving $\beta/b\approx0.027$. When $t<0$, the inner and outer pairs at $k_\mathrm{in,out}^2=(-t\mp\beta|\delta|)/b$ move in opposite directions until the inner pair reaches $\Gamma$ at $\beta|\delta_\mathrm{c}|=-t$. Setting $k_0=(-t/b)^{1/2}$, the small-field shift $k_\mathrm{out,in}\simeq k_0\pm\beta|\delta|/(2bk_0)$ ($|\delta|\ll|\delta_\mathrm{c}|$) is initially linear in $|\delta|$ (with the merged square-root scaling emerging as $k_0\to0$), while near the threshold $k_\mathrm{in}\propto(|\delta_\mathrm{c}|-|\delta|)^{1/2}$, matching the square-root convergence in Fig.~\ref{fig:unmerged}(d). The sum rule $k_\mathrm{in}^2+k_\mathrm{out}^2=2k_0^2$ requires no additional fitting parameters and gives $0.0087$ for $k_0=0.066$. The simulated C-point positions yield $0.034^2+0.087^2\approx0.0087$ at $\delta=0.08$, with a deviation of $\sim5\%$ from $2k_0^2$ at $\delta=0.12$. Using $\beta/b\approx0.040$ extracted at $\delta=0.08$ predicts $|\delta_\mathrm{c}|\approx0.11$, below the full-wave estimate of $0.16$. Figure~\ref{fig:S_phase} summarizes the zero- and finite-threshold regimes in the $(t/\beta,\delta)$ phase diagram.

Equation~(\ref{eq:c2D}) also gives
\begin{equation}
    s_3=-2\beta\delta\,k_x^2\left(t+b\,k_x^2\right),
    \label{eq:s3model}
\end{equation}
which depends only on $k_x$ when $g\delta k_y$ is neglected. For $t<0$, $S_3$ reverses sign across the $S_3=0$ boundaries $k_x=\pm k_0$ pinned at the $\delta=0$ accidental-BIC positions, whereas for $t=0$ it keeps one sign everywhere off the $k_y$ axis. Restoring $g\delta k_y$ adds $2ga_y\delta\,k_y^2$, which is noticeable only near the $k_y$ axis ($|S_3|\lesssim0.03$ in the merged-BIC configuration and $\lesssim0.1$ in the separated-BIC configuration), explaining why all three trajectories in Fig.~\ref{fig:merged}(f) lie in the same hemisphere while the $R=0.04$ and $0.08$ trajectories in Fig.~\ref{fig:unmerged}(f) predominantly occupy opposite hemispheres.

\FloatBarrier
\section{Far-Field Polarization under Negative Magnetic Bias}
\label{app:negative}

\begin{figure}[!hb]
  \centering
  \includegraphics[max width=\linewidth,max height=0.7\textheight]{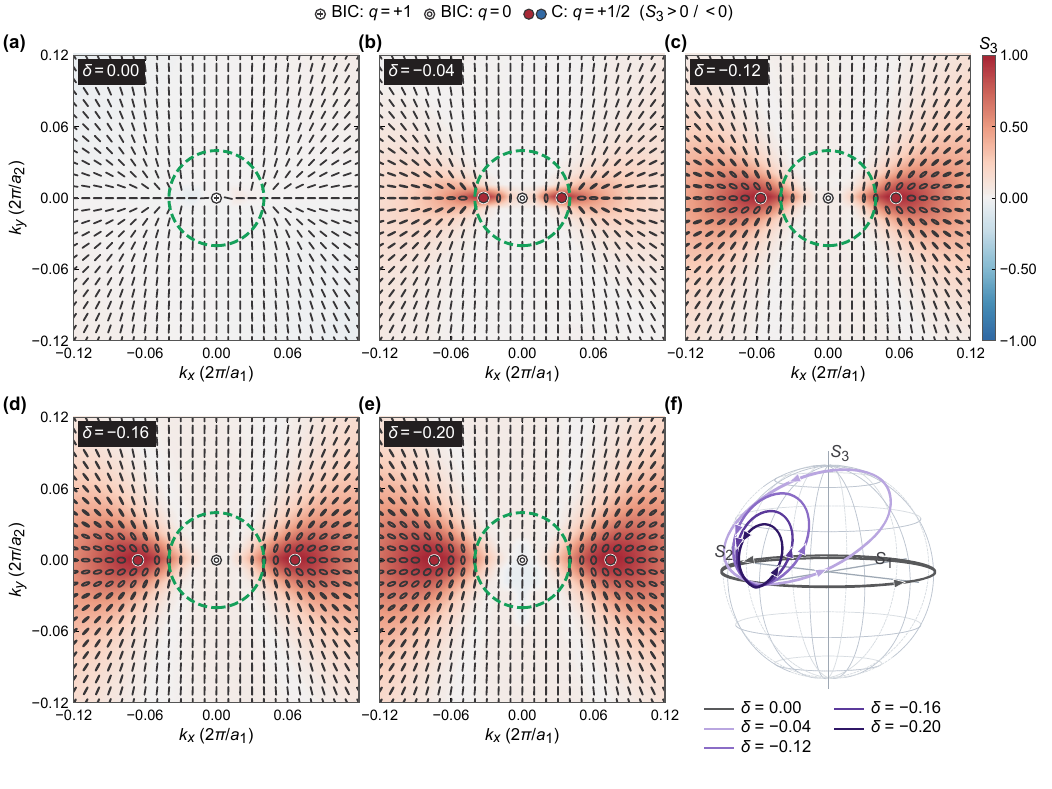}
  \caption{Far-field polarization and Poincar\'e-sphere trajectories in the merged-BIC configuration for $\delta\le0$.
  (a)--(e) Far-field polarization at $\delta=0$, $-0.04$, $-0.12$, $-0.16$, and $-0.20$, with symbols as in Fig.~\ref{fig:merged}. The green dashed circle is the $R=0.04$ sampling loop.
  (f) Poincar\'e-sphere trajectories along this loop for the $\delta$ values in (a)--(e).}
  \label{fig:S_merged_neg}
\end{figure}

\begin{figure}[!htbp]
  \centering
  \includegraphics[max width=\linewidth,max height=0.7\textheight]{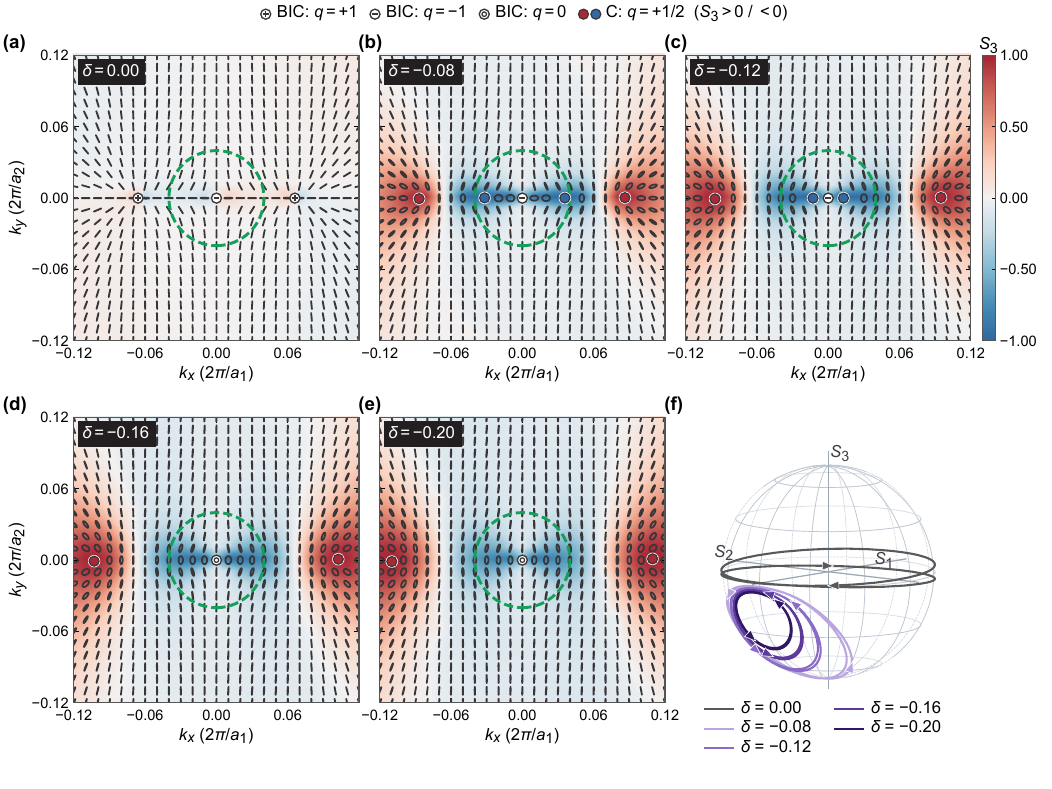}
  \caption{Far-field polarization and Poincar\'e-sphere trajectories in the separated-BIC configuration for $\delta\le0$.
  (a)--(e) Far-field polarization at $\delta=0$, $-0.08$, $-0.12$, $-0.16$, and $-0.20$, with symbols and the sampling loop as in Fig.~\ref{fig:S_merged_neg}.
  (f) Poincar\'e-sphere trajectories along the $R=0.04$ loop for the $\delta$ values in (a)--(e).}
  \label{fig:S_unmerged_neg}
\end{figure}

Figures~\ref{fig:S_merged_neg} and \ref{fig:S_unmerged_neg} present the far-field polarization maps for $\delta\le0$ together with the Poincar\'e-sphere trajectories along the $R=0.04$ loop. In the merged-BIC configuration, $\Gamma$ remains a $q=0$ BIC for all $\delta<0$, and the two $q=+1/2$ C points appear at the same positions as for $\delta>0$ ($k_x\approx\pm0.033$ at $\delta=-0.04$ and $\pm0.057$ at $\delta=-0.12$) but with $S_3>0$.

In the separated-BIC configuration, the inner and outer C-point pairs at $\delta=-0.08$ lie at $k_x\approx\pm0.034$ and $\pm0.087$, matching Fig.~\ref{fig:unmerged}(b) with reversed $S_3$ signs. As $|\delta|$ increases to $0.12$, the inner pair moves to $k_x\approx\pm0.013$ (comparable to the $0.01$ map grid spacing, so its markers in Fig.~\ref{fig:S_unmerged_neg}(c) are taken from Fig.~\ref{fig:unmerged}(d)), before merging into $\Gamma$ at $\delta=-0.16$ to give $q_\Gamma=0$.

The Poincar\'e-sphere trajectories mirror the $\delta>0$ behavior across the equator. In the merged-BIC configuration, the $R=0.04$ loop encloses $q=+1$ and winds twice around the $S_3$ axis for $\delta=0$ and $-0.04$, then becomes non-winding for $|\delta|\ge0.12$ once only the $q=0$ BIC remains inside. In the separated-BIC configuration, the loop encloses $q=-1$ at $\delta=0$ and drops to zero winding for all $\delta\le-0.08$. In both configurations, reversing the sign of $\delta$ preserves all singularity positions and charges while flipping handedness, in agreement with Eq.~(\ref{eq:TC2}).

\FloatBarrier
\section{BIC Branches and C-Point Surfaces in Parameter Space}
\label{app:3d}

\begin{figure}[!htbp]
  \centering
  \includegraphics[max width=\linewidth,max height=0.7\textheight]{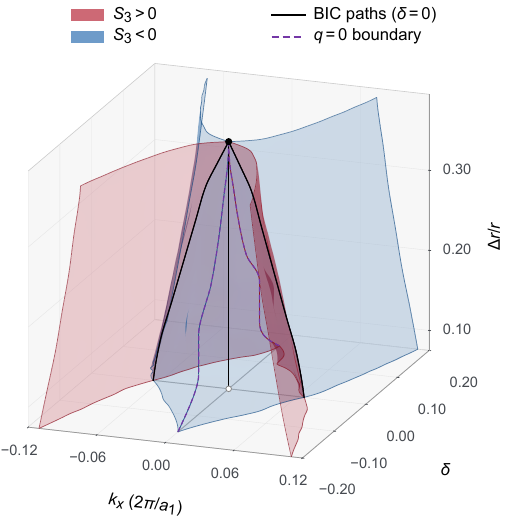}
  \caption{BICs and C points in the $(k_x,\delta,\Delta r/r)$ parameter space at $k_y=0$. Red and blue surfaces locate C points with $S_3>0$ and $S_3<0$, black lines trace BICs with $q\neq0$, and the purple line bounds the region where $q_\Gamma=0$.}
  \label{fig:S_3D}
\end{figure}

Figure~\ref{fig:S_3D} maps the BICs and C points at $k_y=0$ in the three-dimensional parameter space $(k_x,\delta,\Delta r/r)$. The common factor $k_x$ in the resulting one-dimensional form of Eq.~(\ref{eq:model2D}) ensures that both circular radiation amplitudes vanish throughout the $k_x=0$ plane, reflecting the persistence of the symmetry-protected BIC at $\Gamma$ under variations in geometry and magnetic bias.

The off-$\Gamma$ zeros satisfy $t+bk_x^2\mp\beta\delta=0$ within the lowest-order model. At $\delta=0$, the two zero surfaces intersect along the accidental-BIC branches. For $\delta\neq0$, the two surfaces describe C points of opposite handedness. Where these surfaces meet the $k_x=0$ plane, the linear $k_x$ coefficient of at least one circular radiation amplitude vanishes, yielding the critical condition $|\beta\delta|=|t|$ for the boundary of the $q_\Gamma=0$ region shown by the purple dashed line. Crossing this boundary changes the topological charge of the central BIC while preserving its radiation zero.

\FloatBarrier
\begin{backmatter}
\bmsection{Funding}
National Natural Science Foundation of China (Grant Nos.~12304417, 12504362, and 12604593); Natural Science Foundation of Heilongjiang Province of China (Grant No.~YQ2024A007); Fundamental Research Funds for the Central Universities (Grant No.~XNJKKGYDJ2026019).

\bmsection{Acknowledgment}
X.~Liu, J.~Wu, and H.~Meng acknowledge financial support from the National Natural Science Foundation of China. X.~Liu also acknowledges financial support from the Natural Science Foundation of Heilongjiang Province of China and the Fundamental Research Funds for the Central Universities.

\bmsection{Disclosures}
The authors declare no conflicts of interest.

\bmsection{Data availability}
Data underlying the results presented in this paper are not publicly available at this time but may be obtained from the authors upon reasonable request.
\end{backmatter}

\bibliography{references}

\begin{thebibliography}{10}
\newcommand{\enquote}[1]{``#1''}

\bibitem{hsu2013observation}
C.~W. Hsu, B.~Zhen, J.~Lee, \emph{et~al.}, \enquote{Observation of trapped
  light within the radiation continuum,} {\protect\JournalTitle{Nature}}
  \textbf{499}, 188--191 (2013).

\bibitem{hsu2016bound}
C.~W. Hsu, B.~Zhen, A.~D. Stone, \emph{et~al.}, \enquote{Bound states in the
  continuum,} {\protect\JournalTitle{Nature Reviews Materials}} \textbf{1},
  16048 (2016).

\bibitem{azzam2021photonic}
S.~I. Azzam and A.~V. Kildishev, \enquote{Photonic bound states in the
  continuum: from basics to applications,} {\protect\JournalTitle{Advanced
  Optical Materials}} \textbf{9}, 2001469 (2021).

\bibitem{koshelev2018asymmetric}
K.~Koshelev, S.~Lepeshov, M.~Liu, \emph{et~al.}, \enquote{Asymmetric
  metasurfaces with high-{Q} resonances governed by bound states in the
  continuum,} {\protect\JournalTitle{Physical Review Letters}} \textbf{121},
  193903 (2018).

\bibitem{bezus2018bound}
E.~A. Bezus, D.~A. Bykov, and L.~L. Doskolovich, \enquote{Bound states in the
  continuum and high-{Q} resonances supported by a dielectric ridge on a slab
  waveguide,} {\protect\JournalTitle{Photonics Research}} \textbf{6},
  1084--1093 (2018).

\bibitem{lee2012observation}
J.~Lee, B.~Zhen, S.-L. Chua, \emph{et~al.}, \enquote{Observation and
  differentiation of unique high-{Q} optical resonances near zero wave vector
  in macroscopic photonic crystal slabs,} {\protect\JournalTitle{Physical
  Review Letters}} \textbf{109}, 067401 (2012).

\bibitem{gao2016formation}
X.~Gao, C.~W. Hsu, B.~Zhen, \emph{et~al.}, \enquote{Formation mechanism of
  guided resonances and bound states in the continuum in photonic crystal
  slabs,} {\protect\JournalTitle{Sci. Rep.}} \textbf{6}, 31908 (2016).

\bibitem{ovcharenko2020bound}
A.~I. Ovcharenko, C.~Blanchard, J.-P. Hugonin, and C.~Sauvan, \enquote{Bound
  states in the continuum in symmetric and asymmetric photonic crystal slabs,}
  {\protect\JournalTitle{Physical Review B}} \textbf{101}, 155303 (2020).

\bibitem{rybin2017high}
M.~V. Rybin, K.~L. Koshelev, Z.~F. Sadrieva, \emph{et~al.}, \enquote{High-{Q}
  supercavity modes in subwavelength dielectric resonators,}
  {\protect\JournalTitle{Physical Review Letters}} \textbf{119}, 243901 (2017).

\bibitem{koshelev2019nonlinear}
K.~Koshelev, Y.~Tang, K.~Li, \emph{et~al.}, \enquote{Nonlinear metasurfaces
  governed by bound states in the continuum,} {\protect\JournalTitle{ACS
  Photonics}} \textbf{6}, 1639--1644 (2019).

\bibitem{koshelev2020subwavelength}
K.~Koshelev, S.~Kruk, E.~Melik-Gaykazyan, \emph{et~al.}, \enquote{Subwavelength
  dielectric resonators for nonlinear nanophotonics,}
  {\protect\JournalTitle{Science}} \textbf{367}, 288--292 (2020).

\bibitem{wu2021bound}
M.~Wu, L.~Ding, R.~P. Sabatini, \emph{et~al.}, \enquote{Bound state in the
  continuum in nanoantenna-coupled slab waveguide enables low-threshold
  quantum-dot lasing,} {\protect\JournalTitle{Nano Letters}} \textbf{21},
  9754--9760 (2021).

\bibitem{hwang2021ultralow}
M.-S. Hwang, H.-C. Lee, K.-H. Kim, \emph{et~al.}, \enquote{Ultralow-threshold
  laser using super-bound states in the continuum,}
  {\protect\JournalTitle{Nature Communications}} \textbf{12}, 4135 (2021).

\bibitem{qin2025enhanced}
M.~Qin, F.~Wu, T.~Liu, \emph{et~al.}, \enquote{Enhanced third-harmonic
  generation and degenerate four-wave mixing in an all-dielectric metasurface
  via {Brillouin} zone folding induced bound states in the continuum,}
  {\protect\JournalTitle{Physical Review B}} \textbf{111}, 035414 (2025).

\bibitem{qiu2025electro}
H.~Qiu, X.~Tu, M.~Qin, \emph{et~al.}, \enquote{Electro-optically tunable
  second-harmonic generation in lithium niobate metasurfaces boosted by
  {Brillouin} zone folding induced bound states in the continuum,}
  {\protect\JournalTitle{Physical Review B}} \textbf{112}, 085418 (2025).

\bibitem{zhen2014topological}
B.~Zhen, C.~W. Hsu, L.~Lu, \emph{et~al.}, \enquote{Topological nature of
  optical bound states in the continuum,} {\protect\JournalTitle{Physical
  Review Letters}} \textbf{113}, 257401 (2014).

\bibitem{doeleman2018experimental}
H.~M. Doeleman, F.~Monticone, W.~den Hollander, \emph{et~al.},
  \enquote{Experimental observation of a polarization vortex at an optical
  bound state in the continuum,} {\protect\JournalTitle{Nature Photonics}}
  \textbf{12}, 397--401 (2018).

\bibitem{yoda2020generation}
T.~Yoda and M.~Notomi, \enquote{Generation and annihilation of topologically
  protected bound states in the continuum and circularly polarized states by
  symmetry breaking,} {\protect\JournalTitle{Physical Review Letters}}
  \textbf{125}, 053902 (2020).

\bibitem{jin2019topologically}
J.~Jin, X.~Yin, L.~Ni, \emph{et~al.}, \enquote{Topologically enabled
  ultrahigh-{Q} guided resonances robust to out-of-plane scattering,}
  {\protect\JournalTitle{Nature}} \textbf{574}, 501--504 (2019).

\bibitem{kang2022merging}
M.~Kang, L.~Mao, S.~Zhang, \emph{et~al.}, \enquote{Merging bound states in the
  continuum by harnessing higher-order topological charges,}
  {\protect\JournalTitle{Light Sci. Appl.}} \textbf{11}, 228 (2022).

\bibitem{lee2023merging}
S.-G. Lee, S.-H. Kim, and W.-J. Lee, \enquote{Merging and band transition of
  bound states in the continuum in leaky-mode photonic lattices,}
  {\protect\JournalTitle{Laser \& Photonics Reviews}} \textbf{17}, 2300550
  (2023).

\bibitem{bai2025recovery}
H.~Bai, A.~Shevchenko, and R.~Kolkowski, \enquote{Recovery of topologically
  robust merging bound states in the continuum in photonic structures with
  broken symmetry,} {\protect\JournalTitle{Nanophotonics}} \textbf{14},
  899--913 (2025).

\bibitem{ye2020singular}
W.~Ye, Y.~Gao, and J.~Liu, \enquote{Singular points of polarizations in the
  momentum space of photonic crystal slabs,} {\protect\JournalTitle{Physical
  Review Letters}} \textbf{124}, 153904 (2020).

\bibitem{zeng2021dynamics}
Y.~Zeng, G.~Hu, K.~Liu, \emph{et~al.}, \enquote{Dynamics of topological
  polarization singularity in momentum space,} {\protect\JournalTitle{Physical
  Review Letters}} \textbf{127}, 176101 (2021).

\bibitem{liu2019circularly}
W.~Liu, B.~Wang, Y.~Zhang, \emph{et~al.}, \enquote{Circularly polarized states
  spawning from bound states in the continuum,} {\protect\JournalTitle{Physical
  Review Letters}} \textbf{123}, 116104 (2019).

\bibitem{li2026observation}
J.~Li, H.~Qin, W.~Lv, \emph{et~al.}, \enquote{Observation of anomalous
  charge-free bound states in the continuum,} {\protect\JournalTitle{Physical
  Review Letters}} \textbf{137}, 096202 (2026).

\bibitem{gladyshev2022bound}
S.~Gladyshev, A.~Shalev, K.~Frizyuk, \emph{et~al.}, \enquote{Bound states in
  the continuum in multipolar lattices,} {\protect\JournalTitle{Physical Review
  B}} \textbf{105}, L241301 (2022).

\bibitem{ye2026highquality}
W.~Ye, \enquote{High-quality leaky modes with the polarization states fully
  covering the shell of the {Poincar{\'e}} sphere,} {\protect\JournalTitle{ACS
  Photonics}} \textbf{13}, 111--116 (2026).

\bibitem{hu2026robust}
H.~Hu, C.~Zhou, Y.~Zhang, \emph{et~al.}, \enquote{Robust chirality via merging
  accidental {BICs} with net zero topological charge,}
  {\protect\JournalTitle{eLight}} \textbf{6}, 12 (2026).

\bibitem{tu2024magnetically}
Q.-A. Tu, H.~Zhou, D.~Zhao, \emph{et~al.}, \enquote{Magnetically tunable bound
  states in the continuum with arbitrary polarization and intrinsic chirality,}
  {\protect\JournalTitle{Photonics Research}} \textbf{12}, 2972--2982 (2024).

\bibitem{zhao2024spin}
X.~Zhao, J.~Wang, W.~Liu, \emph{et~al.}, \enquote{Spin-orbit-locking chiral
  bound states in the continuum,} {\protect\JournalTitle{Physical Review
  Letters}} \textbf{133}, 036201 (2024).

\bibitem{mo2025brillouin}
H.-C. Mo, W.-J. Zhang, Z.-Y. Wu, \emph{et~al.}, \enquote{Brillouin zone folding
  induced spin--orbit-locking chiral {BIC} and quasi-{BIC},}
  {\protect\JournalTitle{ACS Photonics}} \textbf{12}, 2795--2801 (2025).

\bibitem{gong2026observation}
M.~Gong, Q.~Zhen, Y.~Tang, \emph{et~al.}, \enquote{Observation of chiral bound
  states in the continuum in self-biased magneto-optical photonic crystals,}
  {\protect\JournalTitle{Proc. Natl. Acad. Sci. U.S.A.}} \textbf{123},
  e2536341123 (2026).

\bibitem{lv2024robust}
W.~Lv, H.~Qin, Z.~Su, \emph{et~al.}, \enquote{Robust generation of intrinsic
  {C} points with magneto-optical bound states in the continuum,}
  {\protect\JournalTitle{Science Advances}} \textbf{10}, eads0157 (2024).

\bibitem{wang2023brillouin}
W.~Wang, Y.~K. Srivastava, T.~C. Tan, \emph{et~al.}, \enquote{Brillouin zone
  folding driven bound states in the continuum,} {\protect\JournalTitle{Nature
  Communications}} \textbf{14}, 2811 (2023).

\bibitem{overvig2021chiral}
A.~Overvig, N.~Yu, and A.~Al{\`u}, \enquote{Chiral quasi-bound states in the
  continuum,} {\protect\JournalTitle{Physical Review Letters}} \textbf{126},
  073001 (2021).

\bibitem{hsu2017polarization}
C.~W. Hsu, B.~Zhen, M.~Solja{\v{c}}i{\'c}, and A.~D. Stone,
  \enquote{Polarization state of radiation from a photonic crystal slab,}
  arXiv:1708.02197 (2017).

\bibitem{yin2020observation}
X.~Yin, J.~Jin, M.~Solja{\v{c}}i{\'c}, \emph{et~al.}, \enquote{Observation of
  topologically enabled unidirectional guided resonances,}
  {\protect\JournalTitle{Nature}} \textbf{580}, 467--471 (2020).

\end{thebibliography}

\end{document}